\documentclass[twocolumn]{aastex7}
\usepackage{comment}
\usepackage{xcolor}
\usepackage{commath}
\usepackage{soul}
\usepackage{CJKutf8}
\usepackage[normalem]{ulem}
\usepackage{mathtools}

\def\mso{M_\odot}

\begin{document}

\begin{CJK*}{UTF8}{gbsn}

\title{A path to a wide black hole-white dwarf binary:\\a 25$\,M_\odot$ progenitor for the white dwarf}

\correspondingauthor{Xiao-Tian Xu}
\email{xxu-tdli@sjtu.edu.cn}

\author[orcid=0000-0001-9565-9462,sname='Xu']{Xiao-Tian Xu (徐啸天)}
\affiliation{Tsung-Dao Lee Institute, Shanghai Jiao-Tong University, 1 Lisuo Road, Shanghai 201210, People’s Republic of China}
\email{xxu-tdli@sjtu.edu.cn}  

\begin{abstract}
Gaia Data Release 4 has largely increased the number of dormant stellar-mass black holes (BHs), of which Gaia BH21 and BH27 host white dwarfs (WDs) in wide orbits. 
While wide BH+WD binaries can form through mass transfer from low/intermediate-mass donors, we present an alternative evolutionary pathway, where the WD originates from a $25\mso$ zero-age main-sequence (ZAMS) star.
We show that, in a sufficiently close orbit (1.14\,d) with a 12$\mso$ BH, the fast Case\,A phase strips the donor star to $6\mso$. Later mass transfer phases leave a $1\mso$ remnant in a 347\,d orbit, which is expected to become a WD. In contrast, the initially wider model (2\,d) shows the classical Case\,A evolution, in which fast Case\,A stripping ends near the ZAMS convective-core boundary. This difference highlights the importance of the donor's chemical structure in determining the stripping depth.
We develop an analytical framework using the polytropic assumption and demonstrate that the presence of a compositional-transition region above the convective core weakens Roche lobe filling. This effect depends on the helium abundance gradient, relative radial thickness of this region, and mean molecular weight at its base. While the two donors have similar helium abundance gradients, the shorter-period model exhibits a narrower transition zone and lower mean molecular weight at its base. Both effects favour deeper stripping. Our framework thus provides a physical basis for understanding how the chemical structure of massive stars regulates the depth of binary stripping.
\end{abstract}


\received{}
\revised{}
\accepted{}

\section{Introduction\label{sec:intro}}

Recently, Gaia Data Release 4 has largely increased the number of dormant stellar-mass black holes (BHs) to 26 \citep{Gaia2026arXiv261204279G}. Meanwhile, Gaia\,BH27 is reported separately \citep{El-Badry2026arXiv261205617E}. These new discoveries provide new opportunities to investigate how massive stars form BHs \citep[e.g.,][]{Janssens2022A&A...658A.129J,Kruckow2024A&A...692A.141K,Mapelli2026A&A...713A..58M}. Of those BH systems, two binaries have a white dwarf (WD) companion, Gaia BH21 and BH27. In particular, Gaia\,BH21 contains a WD of $0.37\pm0.03\mso$ and a BH of $10.24^{+0.79}_{-0.73}\mso$ with a  period of $172.78\pm0.13$\,d and an eccentricity of $0.03\pm0.02$ \citep{Gaia2026arXiv261204279G}. This near-circular orbit implies that Gaia BH21 might be formed through a mass transfer process in binary systems, and past binary evolution models of a BH and a low/intermediate-mass star can provide plausible paths to such system \citep{Podsiadlowski2003MNRAS.341..385P}. Meanwhile, the recent discovery of a candidate BH+WD X-ray binary has also stimulated theoretical investigations into the formation of compact BH+WD binaries through enhanced magnetic braking \citep{Yang2025ApJ...986..219Y,Zhang2026arXiv261216580Z}.

Binary interaction also allows a massive star to end up with a WD, as early Case\,A mass transfer \citep[i.e., the mass transfer with a main-sequence mass donor;][]{Kippenhahn1967ZA.....65..251K} can make an initially massive donor star evolve like lower-mass stars \citep{Podsiadlowski2003MNRAS.341..385P}. The most massive WD progenitor star explored in \citet{Podsiadlowski2003MNRAS.341..385P} is $17\mso$. Here we investigate this evolutionary possibility for a $25\mso$ zero-age main-sequence (ZAMS) mass donor with a $12\mso$ BH companion. By comparing two initial orbital periods, we illustrate how the depth of fast Case\,A stripping results in distinct evolutionary outcomes. We then develop an analytical framework to demonstrate how the chemical structure of the donor star affects the ending point of fast Case\,A mass transfer. In Sect.\,\ref{sec:method}, we describe the setup of our numerical experiment. Then, we present the evolutionary histories of our models and our analytical framework (Sect.\,\ref{sec:results}). We summarise our work in Sect.\,\ref{sec:discuss}.

\section{Method\label{sec:method}}

Our binary evolution models were computed by using the 1D stellar and binary evolution code MESA version 10398 \citep[Modules for Experiments in Stellar Astrophysics;][]{Paxton2011,Paxton2013,Paxton2015}. We followed the input physics as those in \citet{Xu2025arXiv250323876X} and \citet{Xu2025arXiv251220054X}, which includes treatments of stellar rotation, compositional mixing, tides, mass and angular momentum transfer, and Eddington-limited BH accretion. We refer to those references for details. The necessary files are publicly available\footnote{\url{https://doi.org/10.5281/zenodo.21785708} \citep{Xu2026_21785708}}, and we refer to these files for detailed numerical setup.

We adopted the metallicity of the Small Magellanic Cloud determined by \citet{Brott2011}, with a customised opacity table for this metallicity. The choice of stellar parameters and stellar wind prescriptions was based on past calibrations \citep{Brott2011}. In addition, the adopted metallicity is about 1/5 of the solar value, which suppresses wind mass loss, allowing us to focus on binary interactions. The mass transfer rate was computed by the \texttt{Roche\_lobe} scheme in the MESA code.
For this controlled experiment, we initialised our models by a binary of a BH and a ZAMS star, while \citet{Xu2025arXiv251220054X} starts with two ZAMS stars. The initial masses of the BH and companion stars were taken to be $12\mso$ and $25\mso$ respectively, and we adopted two initial orbital periods, 1.14\,d (Model\,1) and 2\,d (Model\,2). We evolved Model\,1 until the end of Case\,BB mass transfer and Model\,2 to core helium depletion of the donor star.

\section{Results\label{sec:results}}

\subsection{Evolutionary histories}

\begin{deluxetable*}{rccc|ccccc}[t]
\tablecaption{Initial parameters of our models and their evolutionary outcomes\label{tab:outcomes}}
\tablehead{ & $M_{\rm BH,i}$  & $M_{\rm donor,i}$ & $P_{\rm orb,i}$ & $M_{\rm BH,f}$& $M_{\rm donor,f}$ & $M_{\rm He,c}$ & $M_{\rm CO,c}$ & $P_{\rm orb,f}$ \\
&($\mso$)&($\mso$)&(d)&($\mso$)&($\mso$)&($\mso$)&($\mso$)&(d)} 
\startdata
Model\,1 & 12 & 25 & 1.14 & 12.11 & 1.06 & 1.06 & 1.03 & 347.02 \\
Model\,2 & 12 & 25 & 2.00 & 12.63 & 8.14 & 7.65 & 5.12 & 3.16 \\
\enddata
\tablecomments{The subscripts `i' and `f' indicate the values at the beginning and the end of the evolution, $M_{\rm BH}$ is the black hole mass, $M_{\rm donor}$ is the mass of the donor star, $P_{\rm orb}$ is the orbital period. In addition, we also include the mass of the helium core, $M_{\rm He,c}$, and carbon-oxygen core, $M_{\rm CO,c}$, at the end of the evolution.
}
\end{deluxetable*}

\begin{figure*}[!t]
    \centering
    \includegraphics[width=\linewidth]{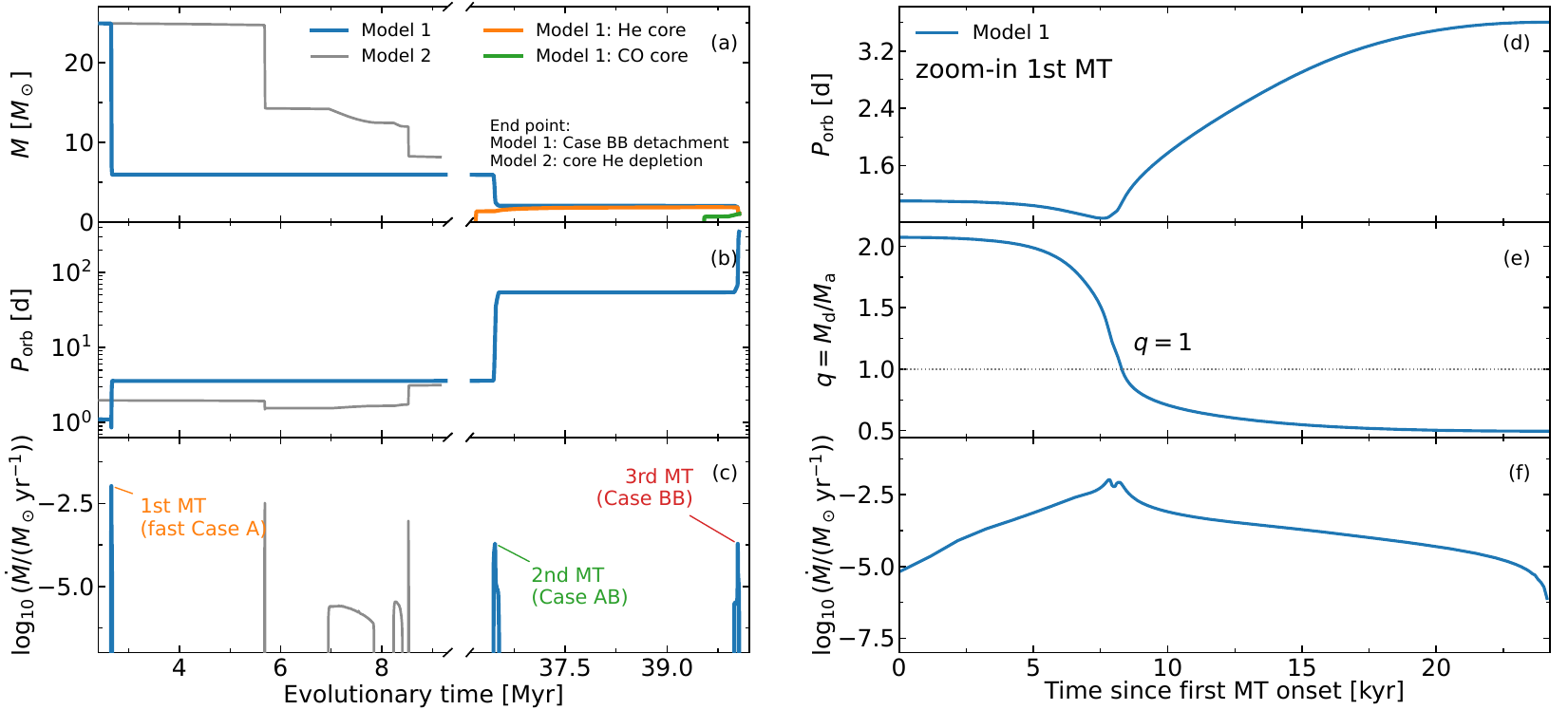}
    \caption{Evolutionary histories of Model\,1 (blue lines) and Model\,2 (grey lines). Panel\,(a)-(c) show the evolution of the donor mass, orbital period, and mass transfer rate. In panel\,(a), we also present the evolution of the helium core mass (orange) and carbon-oxygen core mass (green) of the donor star in Model\,1. In panel\,(c), we indicate the three mass transfer (MT) phases of Model\,1. Panel\,(d)-(f) provide a zoom-in for the 1st MT phase of Model\,1, where panel\,(e) shows the evolution of the mass ratio, defined by donor mass ($M_{\rm d}$) over accretor mass ($M_{\rm a}$).}
    \label{fig:evo}
\end{figure*}

\begin{figure}[!t]
    \centering
    \includegraphics[width=\linewidth]{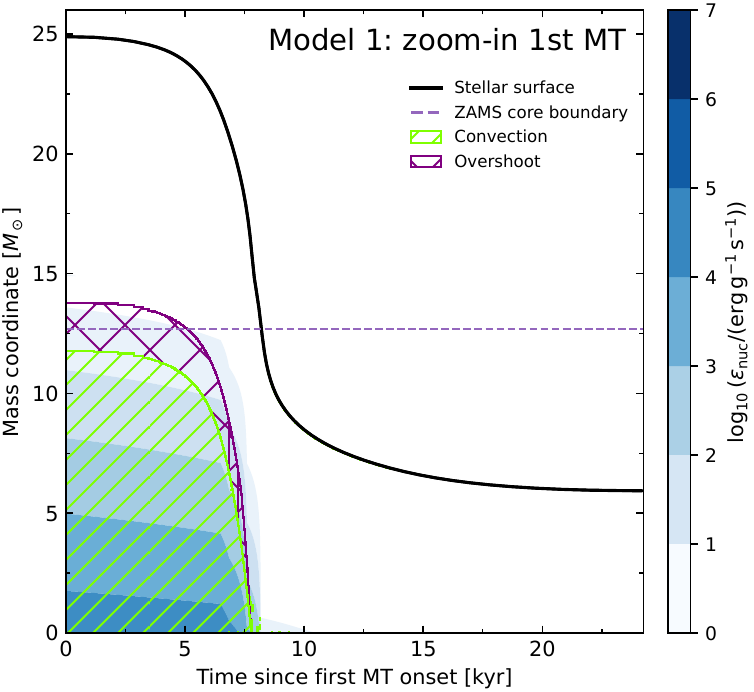}
    \caption{Kippenhahn diagram of the donor star in Model\,1 during the 1st MT phase. Colormap represents the energy generation rate of nuclear reaction, black line is the stellar surface, purple dashed line indicates the mass coordinate of the convective-core boundary at ZAMS  without overshooting, green hatching pattern corresponds to convection, and the purple hatching pattern is overshooting.}
    \label{fig:kipp-model1}
\end{figure}

Table\,\ref{tab:outcomes} provides a summary of the outcomes of our models, and Fig.\,\ref{fig:evo} presents the evolutionary histories. We also provide the Hertzsprung-Russell diagram and the central temperature-central density diagram in App.\,\ref{app:details}. Model\,2 undergoes the canonical evolution of Case\,A system. The mass donor is stripped to about 15$\mso$ by the fast Case\,A phase, corresponding to the mass coordinate of the convective core at ZAMS, $M_{\rm conv,ZAMS}$, \citep{Sen2022,Schurmann2024A&A...690A.282S}, which is followed by a slow Case\,A phase, and another fast mass transfer phase occurs at the core hydrogen depletion of the mass donor \citep[i.e., Case\,AB phase;][]{Wellstein2001}, which strips about 4$\mso$. At core He depletion, it has a He core mass of about 8$\mso$. The orbit remains tight, with a final period of 3.16\,d.

Model\,1 substantially deviates from the canonical picture. The fast Case\,A stripping does not stop at $M_{\rm conv,ZAMS}$, and the mass donor loses about $19\mso$. The subsequent evolution of the system resembles the evolution of a $6\mso$ main-sequence (MS) star with a $12\mso$ BH in a close orbit. The mass donor approaches core hydrogen depletion at around 36\,Myr, triggering a Case AB mass transfer, during which the orbit widens from 3.7\,d to 54\,d and leaves a $2\mso$ helium star. Near around 40\,Myr, the helium star evolves to the helium Hertzsprung gap and fills the Roche lobe again. 
The mass transfer with a helium Hertzsprung gap mass donor is referred to as the Case\,BB type \citep{Dewi2002MNRAS.331.1027D}, which strips most of the helium-rich envelope. 
Since the remaining carbon-oxygen core is compact enough to avoid any further binary interactions in wide binaries, we terminated the evolution right after the Case\,BB phase\footnote{Numerically, this termination was done by a maximal model number in the MESA calculation (\texttt{max\_model\_number = 20000}).}.
While the core has ongoing off-centre carbon burning at the termination, creating a straight-line feature on the $\log_{\rm 10}T_{\rm c}$-$\log_{\rm 10}\rho_{\rm c}$ diagram (Fig.\,\ref{fig:Tc_RhoC}), we expect it to end up with a WD of $1\mso$.

The first mass transfer phase (i.e., fast Case\,A phase) in Model\,1 is the key stage of forming a $1\mso$ WD from a $25\mso$ ZAMS star. Panels (d)-(f) of Fig.\,\ref{fig:evo} provide a zoom-in of this phase. The mass ratio of the binary rapidly decreases until it reaches the turnover mass ratio, where the orbital evolution switches from shrinkage to widening, resulting in the drop in mass transfer rate. 
Figure\,\ref{fig:kipp-model1} presents the Kippenhahn diagram during this fast Case\,A phase. The convective-core mass rapidly decreases to zero, and nuclear burning is strongly suppressed. The reason is that in response to the deep, rapid mass stripping, the temperature and density of the donor star rapidly decrease (Figs.\,\ref{fig:HRD} and \ref{fig:Tc_RhoC}), which strongly suppresses nuclear burning, and the Ledoux criterion gives a rapidly descending convective-core boundary.  

\subsection{Where does fast Case\,A end?}

In this section, we explain the physical reason for the different stripping depth of fast Case\,A phase in Model\,1 and Model\,2.
The MS lifetime of a $25\mso$ star is about 7.6\,Myr according to the detailed stellar evolution models in \citet{Xu2025arXiv250323876X}. In Model\,1, the mass donor has evolved through 35\% of its original MS lifetime at the onset of the fast Case\,A phase, while it is 74\% in Model\,2. This difference suggests that fast Case\,A ends at the layers with a strong helium mass fraction gradient, which has been discussed qualitatively using binary evolution models \citep{Podsiadlowski2003MNRAS.341..385P,Quast2019A&A...628A..19Q,Klencki2022A&A...662A..56K,Sen2023A&A...672A.198S}. In the following, we develop an analytical framework with the polytropic assumption to demonstrate the effects of helium mass fraction gradient on the ending point of fast Case\,A phase. 

Following the framework by \citet{Soberman1997}, we adopted the mass–radius exponent to describe how Roche-lobe filling trends to response to mass change, 
\begin{equation}
    \frac{d \ln (R/R_{\rm L})}{d \ln M} = \zeta_{\rm *} - \zeta_{\rm L},
\end{equation}
where $R$ is the stellar radius, $R_{\rm L}$ is the Roche-lobe radius, $M$ is the stellar mass, $\zeta_{\rm *}$ and $\zeta_{\rm L}$ are the mass-radius exponents of the donor star and its Roche lobe. For $\zeta_{\rm *} - \zeta_{\rm L} >0$, mass loss weakens the strength of Roche-lobe filling. Here $\zeta_{*}$ depends on stellar structure and thermal variables. 
We separate the effects of helium mass fraction, $Y$, as 
\begin{equation}
\zeta_{\rm *} = \frac{d \ln R}{d \ln M} = \zeta_{\rm \phi} +  \left(\frac{\partial \ln R}{\partial Y}\right)_{M, \phi}\frac{d Y}{d \ln M},
\label{eq:zeta-star}
\end{equation}
where $\phi$ denotes other thermal and structure variables, and $\zeta_{\phi}$ represents their effects on $\zeta_{*}$. During a mass transfer phase, $Y$ corresponds to the helium mass fraction of newly exposed material, and $d Y/d M$ is the gradient. We define the compositional contribution as $\zeta_{Y}$, which is
\begin{equation}
    \zeta_{Y}\coloneqq \left(\frac{\partial \ln R}{\partial Y}\right)_{M, \phi}\frac{d Y}{d \ln M}.
\end{equation}
The presence of helium-rich material weakens Roche-lobe filling if $\zeta_{Y}>0$, as $\zeta_{*}=\zeta_\phi + \zeta_Y$.
Due to the adopted Eddington-limited BH accretion, the BH mass remains nearly unchanged. Consequently, when the mass donors are stripped down to the same mass coordinate, the two models have nearly identical mass ratios. Therefore, the effects of differences in mass ratio on the Roche-lobe response ($\zeta_L$) is negligible in this comparison. Moreover, fast Case\,A mass transfer proceeds on the thermal timescale in both models. For donor stars with radiative envelopes, thermal readjustment during thermal-timescale mass transfer is mainly confined to the outermost layers \citep{Ge2010ApJ...717..724G}.  Therefore, we expect qualitatively similar thermal responses in both models, although quantifying the difference of $\zeta_\phi$ in both models is beyond the scope of this work. Therefore, in the following, we focus on isolating the contribution of $\zeta_Y$ to the different stripping depths in the two models. 

In order to obtain the $(\partial \ln R/\partial Y)_{M, \phi}$ term during mass transfer, we consider a hydrostatic thin layer extending from an internal boundary $r_{\rm b}$ to surface $R$. We require this layer to have negligible mass, and $r_{\rm b}$ serves as a boundary condition for investigating how the upper layer  responds to mass loss. We denote the width of this layer as $\Delta r$. For stellar structure, we adopted the ideal-gas equation of state and polytropic pressure ($P$)-density ($\rho$) relation, which is
\begin{equation}
    P = K \rho^{1+1/n} = \frac{k_{\rm B}}{\mu m_{\rm u}}\rho T,
    \label{eq:eos}
\end{equation}
where  $T$ is the temperature, $K$ is the polytropic constant of index $n$, $m_{\rm u}$ is the atomic mass, $k_{\rm B}$ is the Boltzmann constant, and $\mu$ is the mean molecular weight,
\begin{equation}
\begin{split}    
    \mu \simeq \frac{1}{2X+3/4 Y + 1/2Z}= \frac{1}{2 - 5/4Y - 3/2Z},
    \label{eq:mu-XYZ}
\end{split}
\end{equation}
where $X$ is the hydrogen mass fraction, and $Z$ is the metallicity. 

\begin{figure}[!t]
    \centering
    \includegraphics[width=\linewidth]{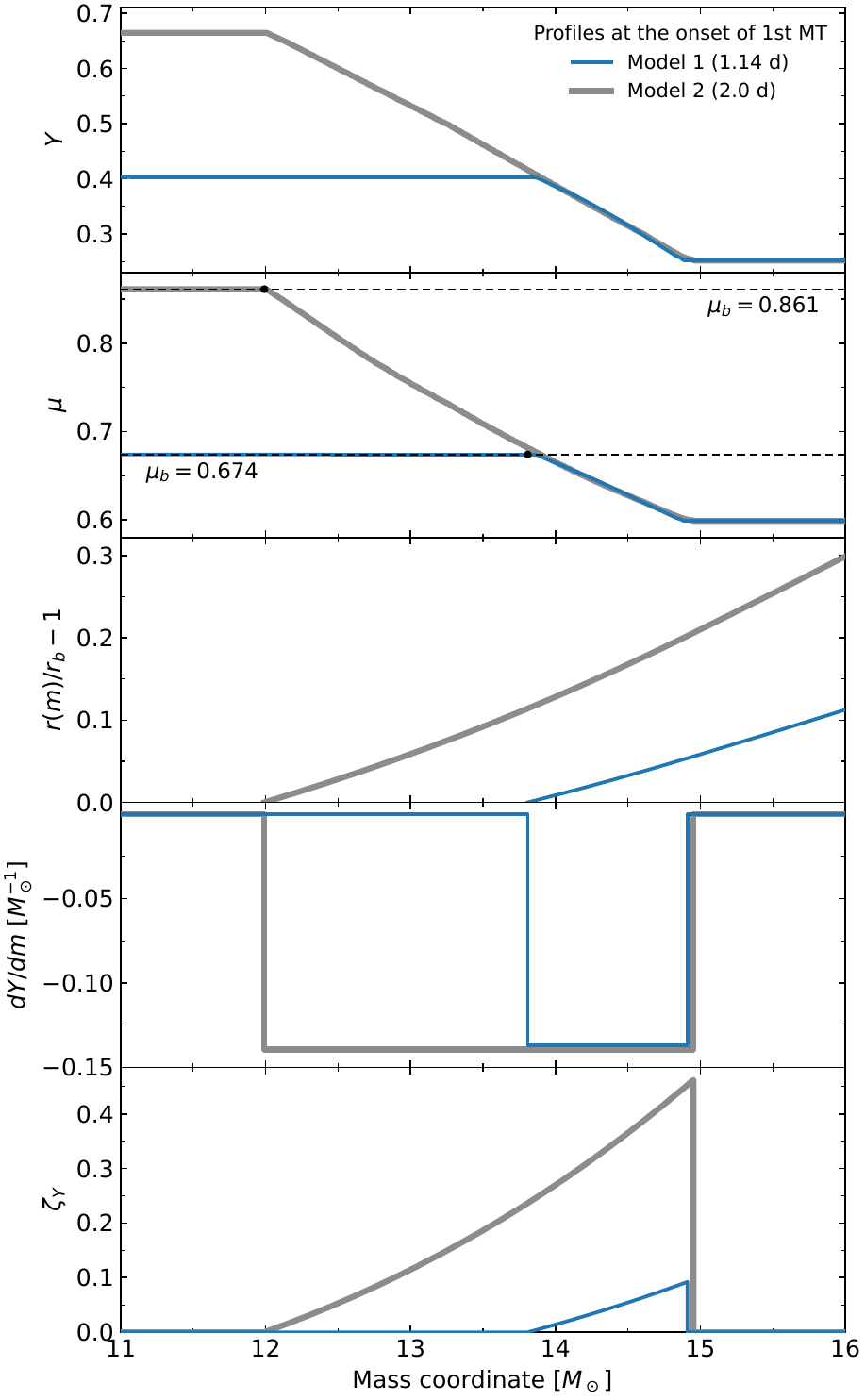}
    \caption{The $\zeta_{Y}$ profile at the onset of the 1st MT phase of Model\,1 (blue) and Model\,2 (grey). The panels from top to bottom present the profiles of helium mass fraction ($Y$), mean molecular weight ($\mu$), the radius term in Eq.\,\eqref{eq:R-Y} ($r(m)/r_{\rm b}-1$), $Y$ gradient ($d Y/d m$), and $\zeta_{Y}$. In the $\mu$ panel, we use black dashed lines to indicate the mean molecular weight at the base of the compositional transition region, $\mu_{\rm b}$.}
    \label{fig:zeta_Y}
\end{figure}

Integrating the hydrostatic equilibrium equation of stellar structure over this layer gives
\begin{equation}
    \int_{\rm 0}^{P_{\rm b}} \frac{d P}{\rho} = G m_{\rm b}\left(\frac{1}{r_{\rm b}}-\frac{1}{R}\right),
    \label{eq:hydro-static}
\end{equation}
where $m_{\rm b}$ is the mass enclosed by the boundary at $r_{\rm b}$, we assumed the pressure at surface is zero, and $P_{\rm b}$ is the pressure at the boundary.
Combining Eq.\,\eqref{eq:eos}, the left hand side becomes
\begin{equation}
    \int_0^{P_{\rm b}} \frac{d P}{\rho} = (n+1)\frac{P_{\rm b}}{\rho_{\rm b}} = (n+1)\frac{k_{\rm B}T_{\rm b}}{\mu_{\rm b} m_{\rm u}},
    \label{eq:hydro-static-2}
\end{equation}
where $T_{\rm b}$ is the temperature at the base, and $\mu_{\rm b}$ is the mean molecular weight at the base.
Combining Eq.\,\eqref{eq:hydro-static} and \eqref{eq:hydro-static-2}, we obtained
\begin{equation}
\frac{1}{R} = \frac1{r_b} -\frac{(n+1)k_{\rm B}T_b} {\mu_bm_{\rm u}Gm_b}.
\label{eq:R-rb}
\end{equation}
where the subscript 'b' denotes quantities evaluated at the boundary. In stellar evolution models, the $Y$ gradient is linear (cf., Fig.\,\ref{fig:zeta_Y}), which gives
\begin{equation}
    Y = Y_{\rm b}  + \frac{d Y}{d M} (M - m_{\rm b}). 
\end{equation}
As a consequence of this linear gradient, we have
\begin{equation}
    \left(\frac{\partial Y}{\partial Y_{\rm b}}\right)_{M,\phi} = 1,
\end{equation}
which leads to 
\begin{equation}
    \left(\frac{\partial\ln R}{\partial Y}\right)_{M,\phi}=\left(\frac{\partial\ln R}{\partial Y_{\rm b}}\right)_{M,\phi}.
    \label{eq:R-Y-0}
\end{equation}
Substituting Eq.\,\eqref{eq:mu-XYZ} and Eq.\,\eqref{eq:R-rb} into Eq.\,\eqref{eq:R-Y-0}, with the partial derivative taken at fixed metallicity, results in
\begin{equation}
\left(\frac{\partial\ln R}{\partial Y}\right)_{M,\phi}= -\frac{5}{4}\mu_{\rm b}\left(\frac{R}{r_b}-1\right)=-\frac{5}{4}\mu_{\rm b}\frac{\Delta r}{r_b}.    
\label{eq:R-Y}
\end{equation}
By definition, we have $R=r_{\rm b}+\Delta r>r_{\rm b}$, which means
\begin{equation}
\left(\frac{\partial\ln R}{\partial Y}\right)_{M,\phi}<0.
\end{equation}
Meanwhile, $Y$ increases inwards in the transition zone above the convective core (cf., Fig.\,\ref{fig:zeta_Y}; i.e., $d Y/ d M<0$). The above conditions lead to
\begin{equation}
    \zeta_{Y} > 0. 
\end{equation}
Therefore, the presence of a $Y$ gradient above the convective core weakens Roche lobe filling. In addition, Eq.\,\eqref{eq:R-Y} suggests that $\zeta_Y$ also depends on mean molecular weight at the boundary $\mu_{\rm b}$  and the thickness of the hydrostatic layer $\Delta r$. 

As a proof of concept, we estimate $\zeta_Y$ using the stellar structure at the onset of the fast Case\,A phase of both models (Fig.\,\ref{fig:zeta_Y}). We used the edge of the inner chemically homogeneous region for $r_{\rm b}$, the mean molecular weight at this location for $\mu_{\rm b}$, and $r(M)$ for $R$. 
In our models, fast Case\,A lasts only about 1-2.5$\times10^{4}\,$yr, during which the changes in the central hydrogen abundance are negligible. Motivated by this short timescale, we assumed that during  the fast Case\,A phase, the stellar structure remains frozen at the profiles at the onset as a first-order approximation \citep[see also][]{Ge2010ApJ...717..724G}
During the MS evolution, the descending convective core leaves a chemical gradient above it. The outer turning point of $Y$ profiles at $15\mso$ roughly corresponds to the location of the convective-core boundary at ZAMS. 
Both models share almost the same slope for $Y$ gradient and the same $\mu$ at $15\mso$. Hence the difference in stripping depth cannot be explained solely by either the exposure of helium-rich material or the steepness of the helium abundance gradient discussed in previous studies. The main cause leading to different $\zeta_{\rm Y}$ is the thickness of the helium-abundance transition region and the composition at the base of this region. The thicker compositional transition zone and higher $\mu_{\rm b}$ in Model\,2 results in $\zeta_{\rm Y}=0.46$ at $15\mso$, while it is $\zeta_{ Y} = 0.09$ in Model\,1. The larger $\zeta_{Y}$ (i.e., larger $\zeta_*$) enhances the tendency of detachment when mass stripping approaches the $15\mso$ location. 

We note that the above analysis should be treated as a qualitative illustration of the effects of the chemical structure of the mass donor on the ending point of fast Case\,A phase. In Fig.\,\ref{fig:zeta_Y}, we interpret $\Delta r$ as the width of the compositional transition region. A quantitative evaluation of $\zeta_Y$ using stellar evolution models requires a physically motivated treatment of $\Delta r$. For example, $\Delta r$ may depend on mass transfer rate, as higher mass transfer rate leads to a deeper stripping for a given time interval. Furthermore, our treatment neglects the finite surface pressure of the donor star during mass transfer \citep{Ge2020}. This approximation may become inaccurate when the inner boundary of the considered layer approaches the stellar surface.

\section{Conclusion and discussion\label{sec:discuss}}

In this work, we have performed a numerical experiment on the evolution of close binaries containing a BH and massive ZAMS star, revealing a potential path to wide BH+WD binaries.  Our model suggests that a $25\mso$ ZAMS star in a sufficiently close orbit (1.14\,d; Model\,1) undergoes markedly deep stripping by a $12\mso$ BH accretor during the fast Case\,A phase, reducing its mass to about $6\,\mso$. On the contrary, fast Case\,A phase ends at the location of the convective core boundary at ZAMS in past detailed binary evolution models \citep[e.g.,][]{Sen2022,Schurmann2024A&A...690A.282S,Xu2025arXiv251220054X}. In the subsequent evolution of Model\,1, it undergoes Case\,AB and Case\,BB phases, leaving a $1\mso$ carbon-oxygen core in a 347\,d orbit, which is expected to evolve into a massive WD. In comparison, increasing the initial orbital period from 1.14\,d to 2\,d result in an $8\mso$ stripped star at core He depletion in a 3\,d orbit. 

The distinct evolutionary outcomes from this narrow orbital period range highlight the role of the chemical structure of the main-sequence mass donor at the onset of mass transfer. We have developed a simplified analytical framework to illustrate how the compositional gradient left by convective core affects the stellar response to mass loss. Our analysis suggests that a higher mean molecular weight at the base of the compositional transition region, a steeper helium mass fraction gradient, or a thicker compositional-transition zone weakens the strength of Roche lobe filling. In our numerical experiment, the thickness of the compositional transition zone is the main cause for the different stripping depth, since  both models have the same slope for helium mass fraction in the transition zone. While this framework provides a qualitative interpretation of our numerical results, a quantitative prediction of the donor mass at detachment requires a more detailed treatment of stellar structure during mass transfer.  

The recent discovery of wide BH+WD binaries, Gaia\,BH21  \citep{Gaia2026arXiv261204279G} and Gaia\,BH27 \citep{El-Badry2026arXiv261205617E}, provides an opportunity to study the formation channels of wide BH+WD binaries. In particular, Gaia\,BH21 might be formed through a mass transfer process in binary systems, indicated by its near-circular orbit. Although the evolutionary path outlined in this work does not reproduce the observed properties of Gaia\,BH21, it might contribute to the population of wide BH+WD binaries. The initial binary parameter space that leads to this evolutionary channel remains to be explored.

\begin{acknowledgments}
We thank the referee for the valuable feedback on the manuscript. The author acknowledges the support by the National Natural Science Foundation of China (grant 12603055)
\end{acknowledgments}

\bibliography{Xu_SMC}
\bibliographystyle{aasjournalv7}

\appendix
\restartappendixnumbering

\section{Further details of our models\label{app:details}}

\begin{figure}
    \centering
    \includegraphics[width=\linewidth]{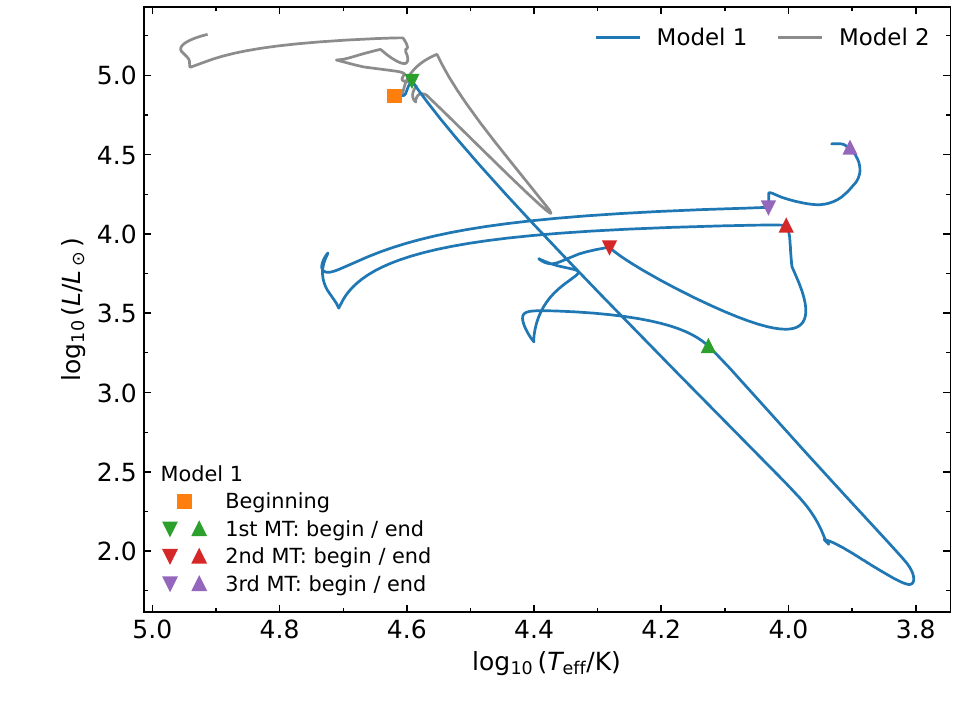}
    \caption{Evolutionary tracks on the Hertzsprung-Russell diagram of Model\,1 (blue line) and Model\,2 (grey line). The orange square marks the starting point of the evolution, and different mass transfer phases are colorcoded (green: 1st MT; red: 2nd MT; purple: Case\,BB). The begin and end of a MT phase are marked by downwards triangle and upwards triangle respectively.}
    \label{fig:HRD}
\end{figure}

Figure\,\ref{fig:HRD} presents the evolutionary tracks on the Hertzsprung-Russell diagram. In Model\,1, the fast Case\,A phase (green triangles) substantially reduce the temperature and luminosity of the star. After reaching the turnover mass ratio, the donor star adjusts to a lower-mass main-sequence star. The Case\,AB phase (red triangles) further strips the hydrogen-rich envelope of the star, and the Case\,BB phase (purple triangles) leaves a carbon-oxygen core. Meanwhile, Model\,2 exhibits a typical evolutionary track of Case\,A systems.

\begin{figure}
    \centering
    \includegraphics[width=\linewidth]{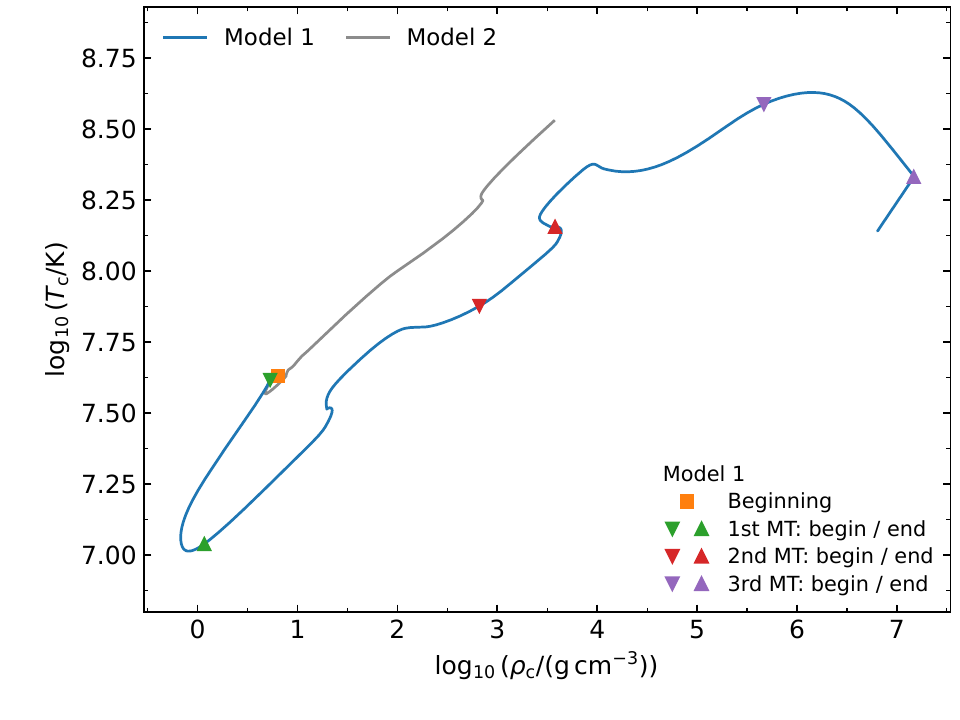}
    \caption{Evolutionary tracks on the central temperature ($T_{\rm c}$)- central density ($\rho_{\rm c}$) diagram of Model\,1 (blue) and Model\,2 (grey). The markers have the same meanings as those in Fig.\,\ref{fig:HRD}.}
    \label{fig:Tc_RhoC}
\end{figure}

Figure\,\ref{fig:Tc_RhoC} presents the evolutionary tracks on the central temperature ($T_{\rm c}$)- central density ($\rho_{\rm c}$) diagram. In response to the fast Case\,A stripping, the mass donor in Model\,1 cools down and becomes less dense, which suppresses nuclear reaction during the mass transfer. Then the sudden changes on the track correspond to different nuclear burning stages. The last straight feature reflects the core expansion related to an off-centre carbon burning \citep{Nomoto1984}. 

\end{CJK*}

\end{document}